%% file: main.tex
\documentclass{egpubl}
\usepackage{eurovis2027}
\SpecialIssueSubmission
\CGFccby
\BibtexOrBiblatex
\electronicVersion
\PrintedOrElectronic
\usepackage[T1]{fontenc}
\usepackage{dfadobe}
\usepackage{cite}
\usepackage{egweblnk}
\usepackage{booktabs}
\input{paper-macros}
\input{authors}
\title[Tasks with Ground Truth]{\papertitle}
\author[R. Bujack et al.]{\parbox{0.99\textwidth}{\centering\paperauthorline}\\
\parbox{0.99\textwidth}{\centering\paperaffiliations}}
\begin{document}
\maketitle
\hypersetup{pdftitle={\papertitle},pdfauthor={\paperfullauthors}}
\begin{abstract}
\input{abstract}
\end{abstract}
\input{content}
\section*{Acknowledgments}
We thank Kei Davis for his help. This work is published under LA-UR-26-30372. It was supported by the National Nuclear Security Administration (NNSA) Advanced Simulation and Computing (ASC) Program under grant number DE-SCL0000089.
OpenAI Codex assisted with literature searches, coding, figure preparation, and the initial draft. The coauthors have rewritten the manuscript and verified the functionality, analyses, figures, references, and interpretations before submission.
\bibliographystyle{eg-alpha-doi}
\bibliography{references}
\end{document}

%% file: paper-macros.tex
\usepackage{amsmath,amssymb}
\usepackage{graphicx}
\usepackage{color}
\newcommand{\papertitle}{From Task Taxonomies to Questions with Ground Truth}
\newcommand{\figureplaceholder}[3]{%
  \IfFileExists{#1}{\includegraphics[width=\textwidth,height=#2,keepaspectratio]{#1}}{%
    \fbox{\parbox[c][#2][c]{0.95\textwidth}{\centering\sffamily
      \textbf{Figure space reserved}\par\medskip
      \small #3\par\medskip\texttt{\detokenize{#1}}}}}}

%% file: authors.tex
\newcommand{\paperauthorline}{R. Bujack$^{1}$, H. N. Nguyen$^{1}$, L.-T. Lo$^{1}$, P. Grosset$^{1}$, A. Shresta$^{2}$, Y. Garg$^{3}$, S. Bose$^{3}$, and C. Heine$^{4}$}
\newcommand{\paperaffiliations}{%
$^{1}$Los Alamos National Laboratory, USA\quad $^{2}$Washington State University, USA\\
$^{3}$University of California, Riverside, USA\quad $^{4}$Leipzig University, Germany}
\newcommand{\paperfullauthors}{Roxana Bujack, Huyen N. Nguyen, Li-Ta Lo, Pascal Grosset, Michael Ballantyne, Yash Garg, Sarosij Bose, Christian Heine}

%% file: abstract.tex
How can we tell whether an automatically generated visualization shows what we need to understand? One approach is to ask a person or vision model to solve tasks from the image and check the answers against the data. To make this approach scalable, we need to automate the generation of the questions, their stimuli, parameters, and correct answers together. To this end, we have collected task families from visualization taxonomies and identified a recurring structure. Many tasks can be written as a combination of four stages: operation, selection, aggregation, and action. We formalize these stages as mathematically precisely defined operators and combine them when their inputs and outputs fit. The individual operators are tied to executable functions that allow deterministic computation of the ground truth answer for any combination. As a proof of concept, we build Scalar Task Studio for two-dimensional scalar colormapping. It supports 462 compatible stage combinations and exports images, prompts, parameters, and computed reference answers. For twelve inputs and thirteen colormaps, the nominal parameter space contains up to $9.13\times10^{18}$ fully discrete settings and additional families with continuous thresholds. 

%% file: content.tex
\input{sections/01-introduction}
\input{sections/02-related-work}

\input{sections/03-framework}
\input{sections/04-examples}
\input{sections/05-application}
\input{sections/06-discussion}
\input{sections/07-future-work}
\input{sections/08-summary}


%% file: sections/01-introduction.tex
\section{Introduction and Motivation}
\label{sec:introduction}
Scientific visualization enables subject matter experts, decision makers, and the general public to gain insight into scientific data through images. Advances in machine learning (ML) are increasingly making it possible to automate the visualization process; rather than relying on visualization experts, users could describe what they wish to understand and have an agent generate an appropriate visualization. 
Recent agents already generate visualization programs, adjust parameters using visual feedback, and operate visualization tools~\cite{liu2024,peterka2025,liu2025}. However, this raises an important question: how can we determine whether an automatically generated visualization is appropriate for the task at hand, i.e., whether it reveals the desired information in a form that is easily accessible to the observer?


Traditionally, visualization quality has been evaluated in user studies, where humans perform tasks and the visualization with highest correctness and lowest completion time is the winner. However, such studies are difficult to scale to the large number of visualizations that automated systems can generate. Existing autonomous metrics that do not rely on a reference image include execution success~\cite{peterka2025}, vision-language model (VLM) as a judge~\cite{berger2024,liu2024,sun2026SASAV}, and reconstruction error~\cite{bujack2026}.Our aim is to lay the groundwork for making task-based automated visualization evaluation possible and scalable. Such an approach requires well-defined questions whose correct answers can be computed from the underlying data.

\begin{figure}[!b]
\centering
\includegraphics[width=\linewidth]{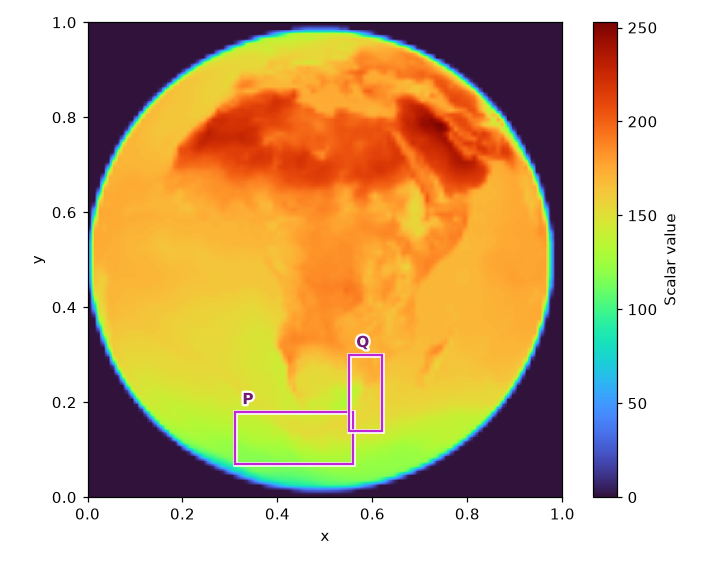}
\caption{A typical visualization task comes with a stimulus, such as this image of the temperature over Africa with annotations, and a question, such as ``Which region has the higher mean value, P or Q?'' In our framework, the operation is the identity, the selection is the rectangles P and Q, the aggregation is the mean, and the action is compare. Many tasks can be decomposed into these four stages.}
\label{fig:motivation}
\end{figure}

Consider the image in Figure~\ref{fig:motivation}. We ask: \emph{Which region has the higher mean value, P or Q?} This short question contains four decisions. We use the original scalar field, select the samples in two rectangles, compute a mean for each rectangle, and compare the two means:
\[
\underbrace{\text{Original field}}_{\text{Operation}}
\to\underbrace{\text{Two rectangles}}_{\text{Selection}}
\to\underbrace{\text{Means}}_{\text{Aggregation}}
\to\underbrace{\text{Compare}}_{\text{Action}}
\]
We can execute exactly these steps on the data to obtain the reference answer Q. Changing the rectangle bounds gives us another question and its answer without writing either by hand. Changing only the colormap gives us a different image of the same numerical task. Replacing the mean with the maximum changes what the viewer must compare while preserving the rest of the construction.

We seek to make this construction available for many scientific visualization tasks. Task examples can serve two purposes. We can use them to train models to interpret visualizations, as chart-specific instruction data already do for chart understanding~\cite{chartinstruct}. We can also compare visualizations through how well a model solves tasks from them, an idea explored for graph representations~\cite{giovannangeli2020} and proposed more broadly for multimodal visualization critics~\cite{berger2024}. Both uses require varied questions and reliable answers. However, a small collection of hand-written examples cannot explore every choice of region, feature, statistic, and visual representation.

Visualization taxonomies give us a rich vocabulary for these questions, but a task name leaves essential decisions open. ``Compare'' does not say what to compare. ``Search'' does not say which quantity or which locations to consider. This creates a gap between abstract tasks
described in visualization taxonomies and the concrete, well-defined questions required for visualization evaluation.



To bridge this gap, we introduce a compositional framework for transforming abstract scientific visualization tasks into well-defined questions with computable ground-truth answers. While the framework is designed to support general scientific data, including 2D and 3D scalar, vector, and tensor fields, as well as visual representations such as volume rendering, streamlines, and tensor glyphs, we demonstrate the approach through Scalar Task Studio, a web application for two-dimensional scalar colormapping. This focused implementation supports 462 compatible stage combinations. With twelve inputs and thirteen colormaps, its nominal parameter space contains up to $9.13\times10^{18}$ fully discrete settings, plus families with continuous thresholds. These counts describe possible specifications before data-dependent rejection and semantic deduplication; Section~\ref{sec:space} explains them in detail.


Our main contributions are:
\begin{itemize}
     \item \textbf{Visualization task synthesis} -- We analyze and synthesize task families from existing visualization taxonomies, identifying the gap between abstract task descriptions and concrete, well-defined questions used in visualization studies
     
     \item \textbf{Development of a compositional framework} -- We introduce four mathematically defined stages: operation, selection, aggregation, and action. These stages can be combined based on their input and output requirements to construct a broad range of well-defined visualization tasks.      
     
     \item \textbf{Automatic ground-truth computation} -- We associate each supported operator with deterministic executable code. By sampling and combining compatible stages, the framework enables the automatic generation of a combinatorial number of task instances whose ground-truth answers can be computed directly from the underlying data. We demonstrate this capability through Scalar Task Studio.
\end{itemize}





%% file: sections/02-related-work.tex
\section{Related Work and Task Selection}
\label{sec:related}
We build on three lines of work: systems that create or evaluate visualizations, methods that generate questions about images, and taxonomies that describe visualization tasks. Our contribution connects the task vocabulary to executable scientific-data queries so that we can generate a question and its answer from one specification.

\subsection{Automatic visualization and task-based evaluation}
AVA, ChatVis, ParaView-MCP, and IntuiTF automate parts of visualization construction through visual feedback, generated code, tool use, or transfer-function optimization~\cite{liu2024,peterka2025,liu2025,wang2025}. SciVisAgentBench evaluates agents on expert-crafted scientific-analysis and visualization workflows~\cite{ai2026}. We address a different part of this process: producing controlled questions about the information a resulting image exposes. Our elementary tasks could become components of a workflow evaluation; we do not automate the workflow itself.

Giovannangeli et al.\ compare graph representations using the performance of trained visual models~\cite{giovannangeli2020}, and The Visualization JUDGE proposes multimodal models as critics of visualization designs~\cite{berger2024}. Reconstruction-based evaluation instead measures how much of the underlying data we can recover from an image~\cite{bujack2026}; Reda et al.\ likewise emphasize the image produced jointly by data and encoding~\cite{reda2026}. We supply task-specific queries and reference answers for such investigations. This lets us probe a chosen property, such as the ordering of regional means, without requiring recovery of the entire field. 

\subsection{Assessment instruments and generated questions}
VLAT and SVLAT develop validated literacy instruments for information and scientific visualization, respectively~\cite{vlat,do2026svlat}. SVLAT also provides a basis for comparing multimodal models with human responses~\cite{do2026mllm}; Wang et al.\ discuss the particular challenges of assessing scientific-visualization literacy~\cite{wang2026literacy}. We use this work to motivate relevant task families, but our goal is to generate new parameterized instances, which do not automatically inherit the validation of the original instrument.

VILA is a close prior work, where it uses a language-model pipeline to generate datasets, charts, and multiple-choice items, then evaluates item quality through expert-informed criteria~\cite{vila}. We instead start with numerical implementations of task stages and derive the prompt and answer from their composition. We leave distractors, scoring, and response formats to the intended study. CCC-Tool by Nardini et al. supplies another useful precedent by testing colormaps on analytic fields and application data~\cite{nardini2021testing}. We add explicit questions and computed answers to the inspection of field structure.

FigureQA, DVQA, PlotQA, and ChartQA show how to build large question collections for charts~\cite{figureqa,dvqa,plotqa,chartqa}. Our tasks concern scientific-data entities such as spatial regions, connected components, critical points, and overlapping windows. The closest conceptual precedent for our answer computation is CLEVR, which associates questions with executable functional programs over structured scenes~\cite{clevr}. We follow that general principle and develop a taxonomy-derived scientific-task vocabulary, four exposed composition stages, and compatibility checks that preserve the groups, attributes, and locations needed downstream. We do not claim executable question generation itself as new.

\subsection{From task taxonomies to executable instances}
Taxonomies organize visualization problems through objects and operations~\cite{wehrend1990}, observed scientific-analysis activities~\cite{springmeyer1992}, and low-level analytic tasks~\cite{amar2005}. Brehmer and Munzner, Schulz et al., and Rind et al.\ provide richer accounts of task goals, inputs, outputs, cardinality, abstraction, and composition~\cite{brehmer2013,schulz2013,rind2016}. Laha et al.\ and Partovi and Iuricich add task perspectives from volume analysis and spatial point clouds~\cite{laha2015,partovi2025}. These works explain how to describe tasks. We take the further implementation step of specifying their parameters and numerical meaning sufficiently well to generate instances and compute answers.

We collected 35 titled works and developed a detailed crosswalk for six taxonomies: Amar et al., Brehmer and Munzner, Schulz et al., Springmeyer et al., Laha et al., and Partovi and Iuricich. We group candidate families by the data and response they require. Table~\ref{tab:families} distinguishes implemented and partial prototype support, unimplemented but composable tasks, and broader activities beyond the scope of our framework. Appendix~A preserves the complete inventory and crosswalk. This curated synthesis gives us a starting vocabulary, not an exhaustive account of every scientific activity.

\input{tables/task-families}

%% file: tables/task-families.tex
\begin{table*}[t]
\centering\footnotesize
\definecolor{taskImplemented}{rgb}{0.0,0.37,0.32}
\definecolor{taskPartial}{rgb}{0.60,0.31,0.06}
\definecolor{taskComposable}{rgb}{0.10,0.30,0.57}
\definecolor{taskBeyond}{rgb}{0.38,0.38,0.38}
\newcommand{\taskstatus}[2]{\textcolor{#1}{\textbf{#2}}}
\setlength{\tabcolsep}{4pt}
\caption{Task families, framework fit, and scalar-prototype coverage. Labels apply to the stated interpretation: ``Implemented'' and ``Partial'' describe prototype coverage; ``Composable'' denotes an unimplemented numerical task that fits the four stages once its rules are specified; ``Beyond scope'' denotes a broader activity requiring reasoning beyond a fixed data query. The final row makes this boundary explicit. Citations identify categories or examples in the six reviewed taxonomies; our groupings, interpretations, and scope judgments are not claims made by those sources.}
\label{tab:families}
\begin{tabular}{@{}p{0.265\textwidth} p{0.275\textwidth} p{0.13\textwidth} p{0.27\textwidth}@{}}
\toprule
Task family and source taxonomies & Example interpretation & Status & Coverage / required extension \\
\midrule
Retrieve value~\cite{amar2005,brehmer2013,schulz2013,springmeyer1992} & Read a value or location at a marked entity. & \taskstatus{taskImplemented}{Implemented} & Scalar values and coordinates. \\
Compute derived value~\cite{amar2005,brehmer2013,schulz2013,springmeyer1992,laha2015} & Retrieve a statistic over selected entities. & \taskstatus{taskImplemented}{Implemented} & Mean, SD, extrema, area, and intervals. \\
Find extremum~\cite{amar2005,brehmer2013} & Locate an optimum of a specified quantity. & \taskstatus{taskImplemented}{Implemented} & Supported quantities; tied locations retained. \\
Characterize distribution~\cite{amar2005,brehmer2013,schulz2013} & Report a specified property of a value distribution. & \taskstatus{taskPartial}{Partial} & Selected moments and bounds only; full distribution description remains open. \\
Find anomalies~\cite{amar2005,brehmer2013,schulz2013} & Locate departures from a reference behavior. & \taskstatus{taskComposable}{Composable} & Specify a baseline, derive deviation, then select/search. \\
Cluster~\cite{amar2005,brehmer2013,schulz2013} & Group entities using a stated similarity relation. & \taskstatus{taskPartial}{Partial} & Threshold connectivity only; general clustering not implemented. \\
Correlate~\cite{amar2005,brehmer2013,schulz2013} & Quantify association of aligned quantities. & \taskstatus{taskPartial}{Partial} & Scalar--coordinate Pearson correlation; multiple scalar arrays deferred. \\
Search~\cite{brehmer2013,schulz2013,springmeyer1992,laha2015} & Locate entities satisfying a predicate. & \taskstatus{taskImplemented}{Implemented} & Threshold and feature searches. \\
Compare~\cite{brehmer2013,schulz2013,springmeyer1992,laha2015} & Compare individual values or group summaries. & \taskstatus{taskImplemented}{Implemented} & Order, difference, and ratio under stated conditions. \\
Juxtapose / list differences~\cite{schulz2013,springmeyer1992,laha2015} & Compare corresponding information across fields. & \taskstatus{taskComposable}{Composable} & Align fields; derive differences or compare summaries. \\
Trend~\cite{amar2005,brehmer2013,schulz2013,laha2015} & Test a specified spatial or temporal relationship. & \taskstatus{taskPartial}{Partial} & Coordinate correlation covers one spatial interpretation. \\
Count~\cite{amar2005,brehmer2013,schulz2013,springmeyer1992,laha2015,partovi2025} & Count samples, components, or feature objects. & \taskstatus{taskImplemented}{Implemented} & Supported entities and connectivity conventions. \\
Classify~\cite{springmeyer1992,partovi2025} & Assign a result to a defined category. & \taskstatus{taskPartial}{Partial} & Correlation classes only; other classes need a decision rule. \\
Presence / absence~\cite{laha2015,partovi2025} & Test whether a specified entity exists. & \taskstatus{taskImplemented}{Implemented} & Existence tests for supported selections. \\
Repetition / pattern~\cite{brehmer2013,laha2015} & Locate repeated or matching structures. & \taskstatus{taskComposable}{Composable} & Define a motif, derive match scores, then search. \\
Spatial understanding~\cite{laha2015,partovi2025} & Determine positions and spatial relationships. & \taskstatus{taskPartial}{Partial} & Coordinates and extents only; richer relations deferred. \\
Shape description~\cite{laha2015} & Report a specified descriptor of an identified shape. & \taskstatus{taskComposable}{Composable} & Select an object; aggregate its geometry to a descriptor. \\
Segmentation / filtering~\cite{amar2005,brehmer2013,schulz2013,laha2015,partovi2025} & Select or partition data by a rule. & \taskstatus{taskPartial}{Partial} & Threshold masks and components; mask-response tasks deferred. \\
Path following / finding~\cite{laha2015} & Locate an endpoint under a stated tracing rule. & \taskstatus{taskComposable}{Composable} & Derive endpoint locations; select a start; retrieve. \\
Orientation~\cite{laha2015,partovi2025} & Determine direction or pose of an identified feature. & \taskstatus{taskComposable}{Composable} & Select a feature; summarize its direction or angle. \\
\midrule
Hypothesis formation~\cite{brehmer2013} & Propose a scientific explanation for observed behavior. & \taskstatus{taskBeyond}{Beyond scope} & Requires domain context and open-ended reasoning. \\
\bottomrule
\end{tabular}
\end{table*}

%% file: sections/03-framework.tex
\section{A Compositional Task Framework}
\label{sec:framework}
The regional comparison in Figure~\ref{fig:motivation} has a simple structure: choose two regions, average the values in each, and compare the two averages. To generate variations, we separate these choices into stages. Each stage specifies what it receives and what it produces.

In scientific visualization, a field assigns a value to each location, usually in two or three dimensions~\cite{schroeder2006vtk}. We write
\[
f:\Omega\subseteq\mathbb{R}^{d}\longrightarrow V.
\]
Here $\Omega$ is the spatial domain, such as a rectangle or a volume, and $V$ is the type of value stored at each location. Temperature is a scalar and velocity is a vector. Other fields contain tensors or complex numbers. For a scalar field, $V=\mathbb{R}$, and $f(x)$ is simply the value at location $x$.

Although we describe a field as a function, we usually store samples on a grid or mesh. VTK, for example, stores values at mesh points or cells. Interpolation fills in values between samples~\cite{schroeder2006vtk}. We use the function to describe the task and specify the sampling and interpolation when we implement it. This lets us describe the same question for different data representations.

\subsection{Four stages}
\label{sec:stage-spaces}
Next we describe the four stages; they can be mixed and matched. 

\begin{figure*}
\centering
\includegraphics[width=\textwidth]{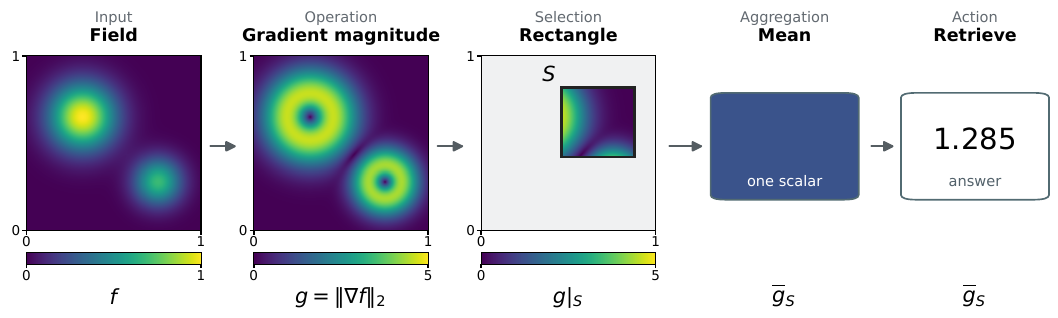}
\caption{From a field to an answer: ``What is the mean gradient magnitude in rectangle $S$?'' The input is $f:\Omega\to\mathbb{R}$ with $\Omega=[0,1]^2$. Operation: $(\Omega\to\mathbb{R})\to(\Omega\to\mathbb{R})$, giving $g=\|\nabla f\|_2$. Selection: $(\Omega\to\mathbb{R})\to(S\to\mathbb{R})$. Mean: $(S\to\mathbb{R})\to\mathbb{R}$. Retrieval input: one value in $\mathbb{R}$. Since each element of each stage has a mathematical definition and an implementation that operates on the scientific dataset, we know that we have to overlay the rectangle bounds on the colormapped image to generate the stimulus and compute the arithmetic mean over the rectangle's area to get the ground truth answer for the task. The intermediate fields explain the computation; the prototype's task stimulus still shows the original field.}
\label{fig:field-pipeline}
\end{figure*}

\textbf{Operation: choose the quantity.}
For the majority of tasks we have in mind, we use identity, $g=f$: the question concerns the original field. When we want a derived , we transform the field first:
\[
D:(\Omega\to V)\longrightarrow(\Omega\to W),
\qquad g=D(f).
\]
This means that an operation takes a field and returns another field on the same spatial domain. The type of the value can change from $V$ to $W$. For example, the gradient of a smooth scalar field is a vector field describing local change. Other examples are computation of the magnitude, derivatives, smoothing, or filtering. Multiple simple operations can be concatenated to form more complex ones, for example applying first the gradient and then the magnitude to an input field. 
Figure~\ref{fig:field-pipeline} starts the selection with a precomputed field of gradient magnitudes, which are high on the steep sides of the two peaks. Its field operation combines gradient and magnitude. For selected vector values, we use the magnitude as an aggregation as described following.

\textbf{Selection: choose where to look.}
We can refer the tasks to may subsets of the original domain, such as one point, two points, a rectangle, or all locations above a threshold. We call the selected set of locations $S$. Selection keeps the field values at these locations:
\[
\operatorname{select}_{S}:(\Omega\to W)\longrightarrow(S\to W).
\]
We write the selected field as $g|_S$, read as ``$g$ restricted to $S$.'' At a single point $x$, this leaves the value $g(x)$ and its location. For a rectangle, it leaves the values inside its bounds. A threshold selects locations according to their values and can produce several separate patches.

We can also select several regions $S_1,\ldots,S_m$. Two rectangles give P and Q in Figure~\ref{fig:motivation}; the regions may overlap. A window search selects every fully contained square of a chosen size and keeps each square's center. 
Feature selections, such as extrema or saddles, instead choose the locations where those features occur. Their number depends on the field.
Multiple simple selections can be concatenated to more complex ones, for example, we can consider all values in a rectangle above a given threshold.

\textbf{Aggregation: summarize the selection.}
We may need to combine values across a region or reduce a vector to a scalar before the action. Aggregation produces the required summary:
\[
A:(S\to W)\longrightarrow U,
\]
where $U$ is the type of the result. For scalar fields, for example, a regional mean or standard deviation gives $U=\mathbb{R}$; Range gives $U=\mathbb{R}^{2}$ containing the minimum and maximum. Geometric summaries can return a center or coordinate bounds. We compute summaries separately: two selected vectors give two magnitudes, two rectangles give two means, and all square windows give one mean per window center. If a point already supplies the requested scalar, $A$ is simply the identity, and we use ``No reduction.'' Some summaries return objects: connected components group neighboring selected cells into regions that we can then count.
Multiple simple aggregations can be concatenated into more complex ones, for example, we can first compute the average vector and then its norm.

\textbf{Action: match the required input.}
What we call action corresponds most directly to what is often called ``task'' in visualization taxonomies~\cite{amar2005,brehmer2013,laha2015,springmeyer1992}. Examples include retrieving temperature at a marked point, finding a density maximum, comparing regional means, ordering features by area, counting connected regions, testing for the presence of a saddle, and classifying a shape. It is worth noting though that some taxonomy labels also specify earlier stages, for example, computing a ``derived value'' can require aggregation, and ``filtering'' defines a selection. Our decomposition makes these semantic differences explicit.

Different actions have different input requirements. Retrieval takes one value at a selected location. Comparison takes values at a few selected locations. Finding takes a field over many candidate locations. With all locations in $\Omega\subseteq\mathbb{R}^{d}$, their inputs have the forms
\[
\begin{array}{ll}
\text{Retrieve:} & \{x\}\to V,\\[2pt]
\text{Compare:} & \{x_1,\ldots,x_m\}\to\mathbb{R},\quad m\geq2,\\[2pt]
\text{Find:} & S\to V,\quad S\subseteq\Omega.
\end{array}
\]
Retrieval and finding can use scalar, vector, or other values. Finding requires a matching criterion. We can search for a specified scalar or vector directly in $V$. Maximum/minimum searches additionally need an ordering, for example through a scalar component or magnitude. The comparison row illustrates scalar ordering; vector norms or complex magnitudes can supply scalar operands through aggregation. For finding, $S$ is the domain of the available values. 


\subsection{Mixing stages and choosing parameters}
\label{sec:mixing}
\begin{figure*}[t]
\centering
\includegraphics[width=\textwidth]{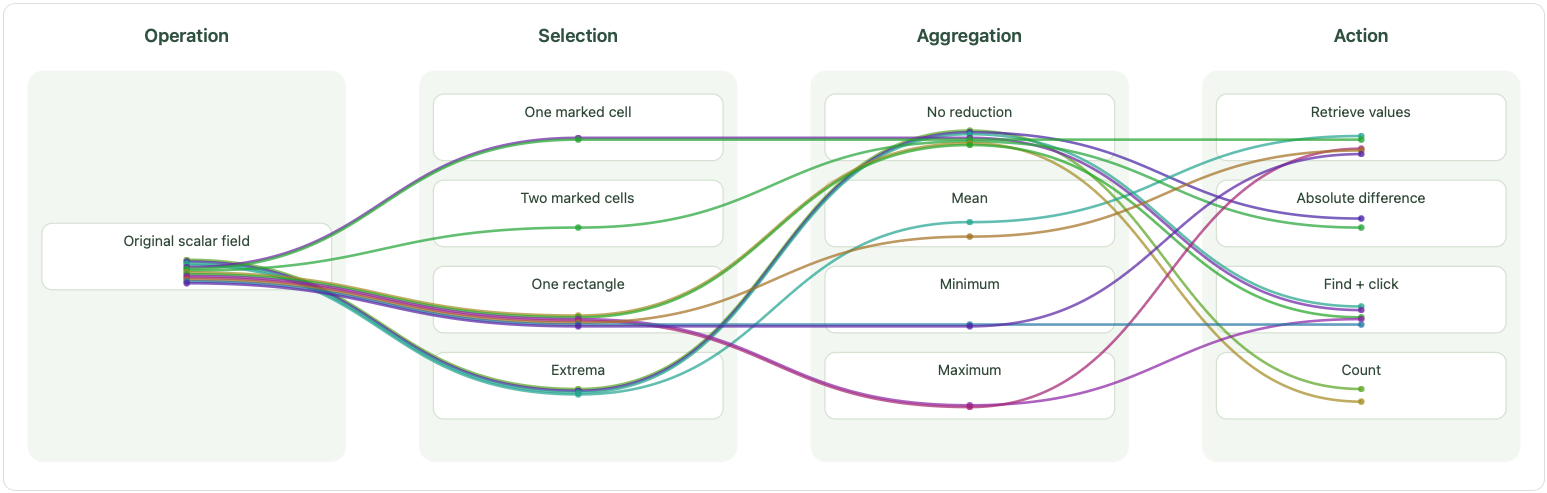}
\caption{The input and output spaces in Section~\ref{sec:stage-spaces} determine if a combination is well defined. We visualize compatible compositions as paths through the four stages. Each colored curve represents one combination in the selected pool. Users can inspect and exclude individual paths before sampling the parameters to remove taks that are not useful for their use case.}
\label{fig:overview}
\end{figure*}

We generate different questions by combining stage choices and varying their parameters. One such example is shown in Figure~\ref{fig:field-pipeline}. The paths in Figure~\ref{fig:overview} illustrate the first kind of variation: each path chooses an operation, selection, aggregation, and action. We call each individual path a stage combination. For example, selecting two regions, taking their means, and comparing them gives one question structure. Selecting all square windows, taking their means, and finding the largest gives another. We can reuse the same mean aggregation in both.

The second variation comes from parameters. They turn such a structure into a concrete task. We call them instances. Rectangle bounds specify where to look; a threshold specifies which values qualify; a window width fixes the search scale. Other parameters are discrete choices, such as looking for a minimum versus a maximum. 
Changing a parameter produces another instance without adding a stage combination. The dataset and visual representation provide further choices. Section~\ref{sec:compatibility} explains which combinations can work together.

\subsection{Compatibility follows the inputs and outputs}
\label{sec:compatibility}
We check compatibility by matching each stage's output space to the next stage's required input space, using the notation in Section~\ref{sec:stage-spaces}. For example, selecting a rectangle $S$ from a scalar field produces a restricted field $S\to\mathbb{R}$. This is exactly the input required by a regional mean, so the stages compose:
\[
(\Omega\to\mathbb{R})
\xrightarrow{\operatorname{select}_{S}}(S\to\mathbb{R})
\xrightarrow{A_{\mathrm{mean}}}\mathbb{R}.
\]
The resulting scalar meets the input requirement for retrieval, as in Figure~\ref{fig:field-pipeline}.

The same regional mean cannot directly supply a comparison of two values. Its output and the comparison's required input have different forms:
\[
\begin{array}{ll}
\text{Mean output:} & \mathbb{R},\\[2pt]
\text{Compare input:} & \{x_1,x_2\}\to\mathbb{R}.
\end{array}
\]
One mean supplies only one scalar; comparison requires two. Selecting two regions $S_1,S_2$ and computing a mean for each would supply the required pair.

Matching spaces alone is not enough because it can still produce trivial tasks. For a single selected scalar sample, $S=\{x\}$, the mean is well-defined but returns the input unchanged: $A_{\mathrm{mean}}(g|_{\{x\}})=g(x)$. We therefore exclude this redundant aggregation even though the spaces match. To retrieve the value at one point, we simply omit the aggregation.

\subsection{One definition for image, prompt, and answer}
The mathematical definitions specify both what a task asks and how to compute its answer. We can translate each stage element into source code and compose these elements according to the task definition. With the input field, parameters, and rendering, wording, and numerical conventions fixed, this gives us a deterministic construction of the image, task prompt, and ground-truth evaluator.

The field and chosen visual representation specify the rendering, including any markers or regions required by the selection. The stage meanings and parameters specify the question, which we express through fixed wording rules. Composing the stage functions gives us an evaluator that computes the answer through arithmetic and logical operations on the input field $f$. This is why the framework offers more than a large task space: every generated question comes with a procedure for computing its correct answer.

For example, the comparison in Figure~\ref{fig:motivation} selects two regions $S_1,S_2$ of a scalar field, computes their means, and compares them. The same region bounds determine the drawn rectangles and the inputs to the mean computations; the same comparison defines the prompt and the correct answer. We can then change the colormap while preserving the question and its answer, allowing us to study how the visual representation affects access to the same information.

%% file: sections/04-examples.tex
\section{Demonstration Tasks}
\label{sec:examples}
We now vary the stages to show what changes in the question and what stays the same. Figure~\ref{fig:motivation} introduced a comparison of regional means. Figure~\ref{fig:examples} adds four tasks selected from exported batches, using different fields and colormaps. We retain their original stimuli and compute their reference answers from the saved input arrays.

\begin{figure*}[p]
\centering
\input{figures/task-panels}
\caption{Four generated tasks illustrate how selection and aggregation change the requested response. (a) We retrieve one marked value without reduction. (b) We compare two selected values through their absolute difference. (c) We reduce a region to its minimum and retrieve it. (d) We select global minimum plateaus and ask for a qualifying location. Each panel uses its original exported stimulus; the records retain exact prompts, parameters, and full-precision answers. We round displayed numerical answers to six decimal places. The mammogram input contains screenshot intensities, not physical tissue measurements.}
\label{fig:examples}
\end{figure*}

\paragraph{From individual values to regional summaries.}
In Figure~\ref{fig:examples}(a), we select one marked cell and retrieve its value. We do not aggregate it because we already have one number. Selecting two marked cells supplies two operands for a difference, as in panel (b). Selecting a rectangle instead supplies multiple samples, so we can reduce them to a minimum before retrieval, as in panel (c). Adding a second rectangle and changing the reduction to a mean returns us to the comparison in Figure~\ref{fig:motivation}. We can thus reuse retrieval and comparison across different selections without giving them ambiguous operands.

\paragraph{From a marked region to a spatial search.}
Suppose we want the window with the greatest variation for a region chosen in advance. We select every fully contained square window, compute its population standard deviation, and find a window with the largest result. We sample the width and requested extremum. We also show either a ruler or a reference square, because the viewer needs to know the search scale. The executor checks all candidates and retains ties. Appendix~B shows both size cues and the questions that share each image.

\paragraph{From scalar conditions to feature objects.}
A threshold can define the selection instead of a drawn rectangle. We can measure its area and divide by the whole field's area, or form connected components and count them. We leave the image unmarked because highlighting the qualifying cells would reveal part of the answer. Extrema and saddles provide feature-based selections. In Figure~\ref{fig:examples}(d), we select global minimum plateaus and ask the viewer to locate one; changing the action to count would ask how many such objects exist. A saddle-location question follows the same structure, provided the field contains a qualifying saddle.

These examples illustrate a useful separation: different questions can share an image. With the data and colormap fixed, only the selection annotations and their geometry change the rendering. Aggregation and action change what we ask about it. Appendix~B exploits this separation to show all 462 compatible combinations under seven shared images, fixing their marker geometry and recomputing every answer.

%% file: figures/task-panels.tex
\begin{minipage}[t]{0.485\textwidth}
\centering\textbf{(a) Retrieve a marked value}\par\smallskip
\includegraphics[width=0.94\linewidth]{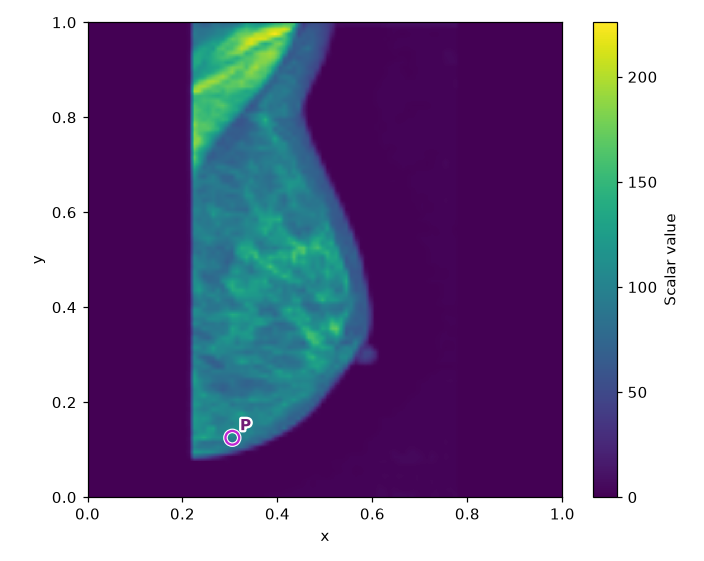}\par
\raggedright\footnotesize
\textbf{Field / map.} CCC mammogram intensity / viridis.\par
\textbf{Stages.} Original field $\to$ one marked cell $\to$ no reduction $\to$ retrieve.\par
\textbf{Prompt.} What is the value at point P? Return one number.\par
\textbf{Parameter.} $P=(0.305,0.125)$.\par
\textbf{Answer.} $98.692657$.
\end{minipage}\hfill
\begin{minipage}[t]{0.485\textwidth}
\centering\textbf{(b) Compare two selected values}\par\smallskip
\includegraphics[width=0.94\linewidth]{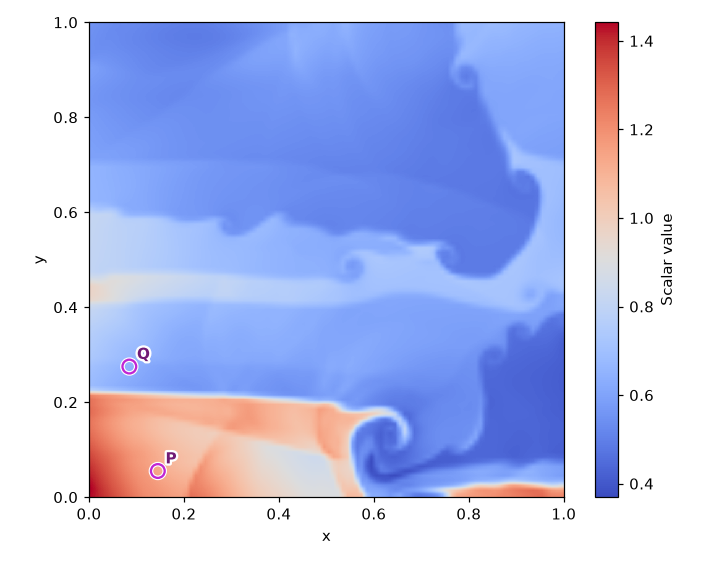}\par
\raggedright\footnotesize
\textbf{Field / map.} Euler density / coolwarm.\par
\textbf{Stages.} Original field $\to$ two marked cells $\to$ no reduction $\to$ absolute difference.\par
\textbf{Prompt.} What is the absolute difference between the values at points P and Q? Return one number.\par
\textbf{Parameters.} $P=(0.145,0.055)$; $Q=(0.085,0.275)$.\par
\textbf{Answer.} $0.488439$.
\end{minipage}
\par\bigskip
\begin{minipage}[t]{0.485\textwidth}
\centering\textbf{(c) Retrieve a regional minimum}\par\smallskip
\includegraphics[width=0.94\linewidth]{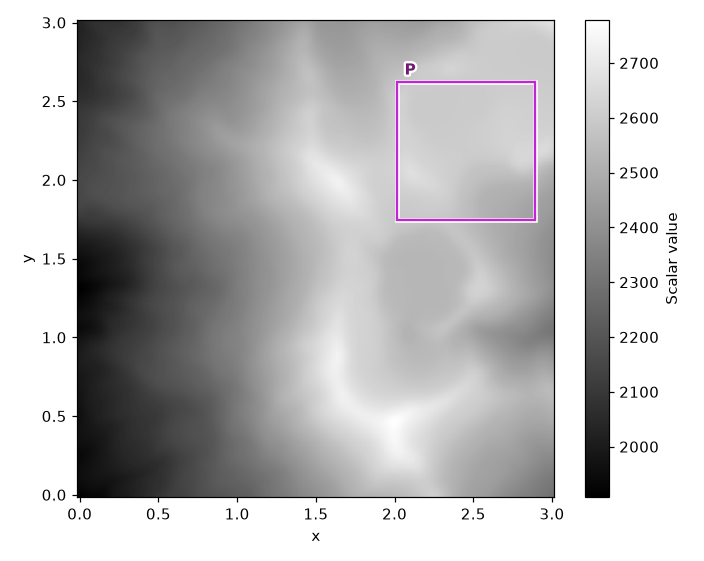}\par
\raggedright\footnotesize
\textbf{Field / map.} Terrain / gray.\par
\textbf{Stages.} Original field $\to$ one rectangle $\to$ minimum $\to$ retrieve.\par
\textbf{Prompt.} What is the minimum value in region P? Return one number.\par
\textbf{Bounds.} $x\in[2.0151,2.8938]$; $y\in[1.7424,2.6211]$.\par
\textbf{Answer.} $2453.099827$.
\end{minipage}\hfill
\begin{minipage}[t]{0.485\textwidth}
\centering\textbf{(d) Locate a feature}\par\smallskip
\includegraphics[width=0.94\linewidth]{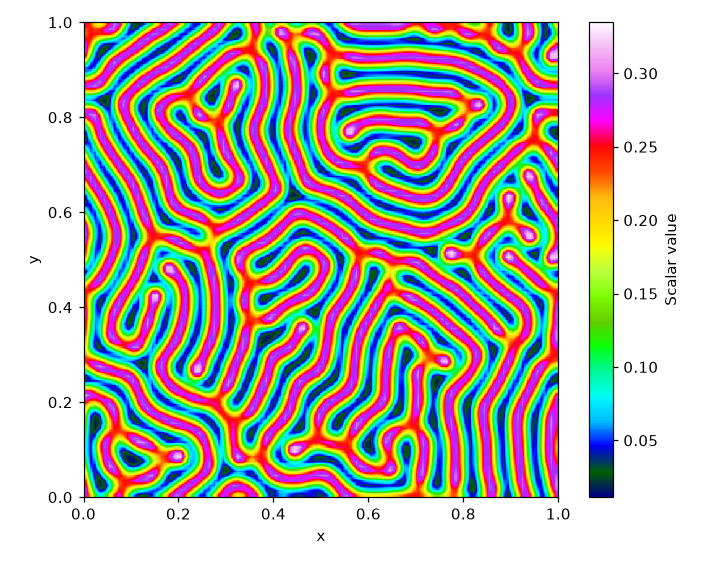}\par
\raggedright\footnotesize
\textbf{Field / map.} Gray--Scott concentration / gist\_ncar.\par
\textbf{Stages.} Original field $\to$ extrema $\to$ no reduction $\to$ find.\par
\textbf{Prompt.} For global minimum plateaus (8-connected, each plateau counted once; field boundaries included), click the center of any qualifying cell. All ties are accepted.\par
\textbf{Parameters.} Minimum; global only.\par
\textbf{Answer.} One accepted cell center: $(0.105,0.075)$.
\end{minipage}

%% file: sections/05-application.tex
\section{Scalar Task Studio}
\label{sec:application}
\begin{figure*}[t]
\centering
\includegraphics[width=\textwidth]{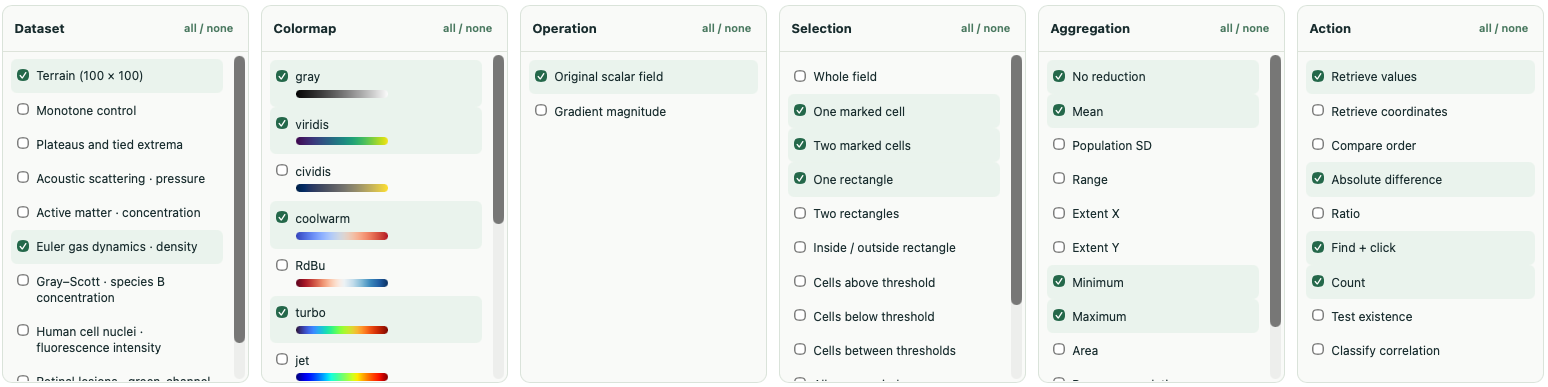}
\caption{We select a task pool through six columns: dataset, colormap, and the four stages. The checked entries define the choices available to the sampler; the scrollable columns contain additional options. Before generating instances, we check which combinations fit and expose their parameter spaces.}
\label{fig:application}
\end{figure*}

We built Scalar Task Studio to make the task space inspectable and usable without writing a program for each question. Users select pools of datasets, colormaps, and stage options, then request a number of tasks (Figure~\ref{fig:application}). They can also upload their own fields and colormaps. We show compatible paths as colored curves or a list (Figure~\ref{fig:overview}), so users can exclude combinations before generation. For each path, we report its independent discrete choices and continuous parameter dimensions.

Table~\ref{tab:stages} lists all implemented stage options. Their parameters instantiate the choices described in Section~\ref{sec:mixing}. We implement the space and operand requirements from Section~\ref{sec:compatibility} as checks on each candidate path. The prototype of the Scalar Task Studio is available at \url{https://scalar-task-studio.onrender.com/}. 

\input{tables/available-stages}

\subsection{Computing reference answers}
For every implemented stage, we provide a corresponding computation on the data. A marked point retains its grid position, a rectangle creates a sample mask, and a threshold applies a scalar comparison. We then evaluate the selected statistic or object collection and apply the action. For the task in Figure~\ref{fig:motivation}, these steps produce the two masks, their means, and the comparison Q. We generate the prompt from the same stages and parameters, so the wording and answer refer to the same query.

We support square scalar arrays with square cells. We prepare the downloaded examples and terrain at no more than $100\times100$ samples, using area-weighted averaging before color mapping. This keeps the demonstration inputs manageable while preserving their spatial extent. Uploaded arrays retain their supplied resolution within the accepted limits. We compute answers on the prepared array, not on a higher-resolution source that the viewer never sees. Downloaded fields use normalized raster coordinates; we retain original source coordinates in provenance when available.

We choose inputs with different spatial structures: smooth variation, shocks, repeated patterns, and isolated features. Our twelve inputs comprise two synthetic controls, the project's terrain array, four snapshots from The Well~\cite{ohana2024well} (acoustic pressure, active-matter concentration, Euler density, and Gray--Scott species B), two biomedical intensity images distributed through scikit-image (cell nuclei and a retinal crop), and three supplied CCC-Tool screenshots~\cite{nardini2021testing} (two globe views and a mammogram). These inputs provide variety; we do not treat the two globe views as independent simulations.

We used the SciVis catalog~\cite{nguyen2026sciviscatalog} to find candidate data and obtained the arrays from the providers named above. We record source links, citations, versions, selected variables and times, preparation steps, and hashes. The terrain's original external source and the underlying sources of the supplied CCC screenshots still need confirmation.

For the CCC screenshots, we can recover image intensities, not the original physical values. We average their near-gray RGB code values, remove corner marks in the globe backgrounds, and pad the images to a square before area averaging. Padding preserves the mammogram's proportions. We retain the 0--255 intensity scale and include background and padding in the task field. Consequently, the comparison in Figure~\ref{fig:motivation} concerns raster intensities, not temperature or geographic area.

We interpolate scalar samples bilinearly before applying the colormap. Statistics and threshold masks use the task grid; point evaluation and saddle detection follow the interpolation convention. The prototype's ``gradient magnitude'' uses the largest absolute difference to an incident horizontal or vertical neighbor, divided by grid spacing. This measures discrete local variation instead of the Euclidean norm of a centered-difference gradient. We record the convention and display the original scalar field for gradient tasks.

To make feature questions reproducible, we also fix their object definitions. We use 8-connectivity for extremum plateaus and give each plateau one scalar value in object means. Threshold components use 4-connectivity. For saddles, we find isolated stationary points strictly inside bilinear patches. Given $\phi(u,v)=a+bu+cv+duv$, we retain $u=-c/d$ and $v=-b/d$ when $d\neq0$ and both coordinates lie strictly between zero and one. We exclude patch edges, vertices, and degenerate stationary sets. These conventions define the questions we generate; changing them can change a count or accepted location.

\subsection{Images and output records}
We render the original field with the chosen colormap and selection annotations. With dataset, colormap, normalization, and interpolation fixed, only marker positions, rectangle bounds, and window-size cues change the image. Operation, aggregation, and action change the question and reference answer. Several selections share an unmarked image: whole field, thresholds, extrema, and saddles. One rectangle can also support either a one-region task or an inside/outside comparison. We specify these distinctions in the prompt instead of revealing the qualifying cells through an overlay.

We export each task's stages, independent parameters, prompt, image reference, answer type, computed answer, and provenance. We store fixed numerical conventions and derived quantities separately from sampled parameters. Users can download a CSV table, an image ZIP, illustrated Markdown, or a complete ZIP with inputs, colormaps, and the generation manifest. The complete bundle supports reproduction; an evaluation must withhold its source arrays and answers from the respondent.

We leave scoring to the user because a study may require multiple choice, an exact number, an approximate estimate, or a location. The generator supplies the reference result without prescribing distractors, numeric error thresholds, or click tolerances. Numerical equality rules used in computing a reference are distinct from rules for grading a response.

\subsection{Sampling and the size of the space}
\label{sec:space}
We start with uniform sampling so that each included stage combination has the same candidate probability. We then sample a dataset and colormap independently and sample discrete parameters uniformly over their stated alternatives. Thresholds are uniform between the analysis field's minimum and maximum; we sort two draws for an interval selection. We reject invalid instances after sampling. This conditioning means that accepted instances need not follow the original distribution, and equal probabilities for stage combinations do not imply equal frequencies for individual menu options.

To estimate the size of the resulting space, we count independent parameter choices. On a grid with $N$ samples per side, we have $N^2$ marked-cell positions and $N^2(N^2-1)$ ordered pairs of distinct positions. We choose a rectangle through two distinct grid boundaries on each axis, giving
\[
R_N=\binom{N+1}{2}^{\!2}
\]
rectangles and $R_N^2$ ordered rectangle pairs before validity checks. Window widths, size cues, extremum types and scopes, correlation directions, and interval projections contribute further discrete factors. We multiply these choices, include datasets and colormaps, and sum by the number of continuous parameters to obtain Table~\ref{tab:space}. The two-rectangle example illustrates why these counts grow quickly: moving any of its four boundaries per rectangle can define another instance.

\begin{table}[t]
\centering\small
\caption{Nominal parameter-space upper bounds for all 462 compatible tuples, twelve inputs, and thirteen colormaps. Continuous values vary within the selected analysis field's range. These counts precede instance rejection and semantic deduplication.}
\label{tab:space}
\begin{tabular}{lr}
\toprule
Continuous dimensions & Discrete settings \\
\midrule
0 & 9,131,306,297,235,551,104 \\
1 & 19,968 \\
2 & 9,984 \\
\bottomrule
\end{tabular}
\end{table}

We reproduce the counts from the compatibility and parameter-domain code and preserve input hashes with the manuscript. Rectangle pairs dominate the fully discrete space. Some settings fail on particular fields, and others repeat the same effective question. For example, several thresholds can select exactly the same cells. Continuous parameter freedom therefore does not imply infinitely many distinct questions.

Within each batch, we reject exact repeated records using a fingerprint of the input contents, stages, parameters, conventions, prompt, and answer. Changing an identifier or seed does not make a task new. We bound retries and report shortfalls in the manifest, so users can see when their selected pool cannot supply the requested number of distinct valid tasks.

%% file: tables/available-stages.tex
\begin{table}[t]
\centering\small
\caption{Complete stage inventory of the scalar-field prototype. Counts refer to menu options. The stage contracts admit 462 combinations; data-dependent validity is checked when an instance is generated.}
\label{tab:stages}
\begin{tabular}{@{}p{0.17\linewidth} p{0.78\linewidth}@{}}
\toprule
Stage & Available options \\
\midrule
Operation (2) & Original scalar field; Gradient magnitude. \\
\addlinespace[3pt]
Selection (12) & Whole field; One marked cell; Two marked cells; One rectangle; Two rectangles; Inside / outside rectangle; Cells above threshold; Cells below threshold; Cells between thresholds; All square windows; Extrema; Saddle points. \\
\addlinespace[3pt]
Aggregation (11) & No reduction; Mean; Population SD; Range; Extent X; Extent Y; Minimum; Maximum; Area; Pearson correlation; Connected components. \\
\addlinespace[3pt]
Action (9) & Retrieve values; Retrieve coordinates; Compare order; Absolute difference; Ratio; Find + click; Count; Test existence; Classify correlation. \\
\bottomrule
\end{tabular}
\par\smallskip\raggedright\footnotesize
Population SD denotes population standard deviation. Range returns the minimum and maximum scalar values; Extent X and Extent Y return the corresponding coordinate bounds. No reduction passes the selection to the action without aggregation.
\end{table}

%% file: sections/06-discussion.tex
\section{Discussion and Limitations}
\label{sec:discussion}
\subsection{Which valid tasks are useful?}
Our contracts tell us whether a computation makes sense, but they cannot tell us whether its question is worth asking. For example, whole field $\to$ no reduction $\to$ find asks the viewer to click any cell. Counting all cells mainly reveals the raster size, and comparing equal geometric extents may require no scalar-value reading at all. We can generate correct answers to these tasks, yet they may tell us little about a colormap.

We reject some immediate redundancies, such as averaging one scalar sample, and let users exclude unwanted paths. Choosing useful tasks still requires a purpose: what information should the viewer recover, and does the image make that information available? Very small features, nearly equal values, or exact arithmetic over many samples can make a valid question unrealistic for an unaided viewer. We therefore need to distinguish the precision of the computed reference from the precision a study should demand of a response.

\subsection{When are two tasks the same?}
We encounter three kinds of non-uniqueness. A question can have several correct answers, such as tied extrema or multiple saddles; we preserve the accepted set. Different parameter settings can also define the same query: thresholds between consecutive scalar values select the same cells, and swapping operands leaves an absolute difference unchanged. Finally, we can sometimes decompose one question in different ways. We might compute a window statistic as a derived field before selection or aggregate over selected windows. We choose a decomposition that makes generation explicit, without claiming a unique normal form.

Our fingerprint removes exact record repetitions, not all these equivalences. We intentionally treat a colormap change as a new stimulus even when the numerical query stays fixed. Future datasets should track stimulus, query, and answer identity separately. When training a model, we should keep closely related variants in the same data split to avoid testing on near-copies of training questions.

\subsection{What still requires more specification?}
Table~\ref{tab:families} separates missing implementations from the framework's scope. Its composable entries have a numerical interpretation within the four stages, but need additional operators and parameters. ``Find an anomaly'' needs a baseline and anomaly criterion. A pattern query needs a motif and similarity measure. Shape and orientation need geometric descriptors. Likewise, threshold connectivity supplies one grouping rule, not every interpretation of clustering. The table gives an endpoint query as a composable interpretation of path following; a full trace would also need a path response type. Our current interface lacks both, as well as arbitrary operation chains, multi-field comparisons, and interactive viewpoint changes.

The beyond-scope entry illustrates a different limitation: some scientific activities require more than a predetermined answer on the supplied data. Forming hypotheses, deciding whether a feature matters scientifically, integrating external knowledge, and explaining a finding depend on context. Scientific-analysis and task taxonomies place our elementary questions within this larger process~\cite{springmeyer1992,brehmer2013}. We use them as measurable instances of information access, not as a complete account of scientific work.

\subsection{If we can compute the answer, why visualize?}
For a fully specified numerical query, direct computation is often the best way to obtain the answer. But a scientist may not yet know which region to compare, which feature to investigate, or which relationship deserves a question. We use visualization to find such questions and connect observations to explanations. A controlled test necessarily fixes one part of that process. It asks whether a representation gives a viewer access to information that may matter within a broader investigation.

This distinction explains why we need both the data-side executor and the image. We use the executor to establish what the data say, and the image to test what the viewer can recover. We must therefore control access to arrays and answers. We should also test whether a model uses the image at all: Li et al. show why visualization question answering needs comparisons with image-free conditions~\cite{li2025recall}. Image-removal and stimulus-change controls can expose shortcuts based on wording or dataset regularities. Generating fresh instances alone does not eliminate them.

\subsection{What our prototype demonstrates}
We executed one example for each of the 462 compatible combinations and preserved their parameters, images, and full reference answers. We also checked selected illustrated answers independently and exercised compatibility, numerical cases, exports, and failure handling in software tests. This establishes the construction of the documented examples. We have not yet evaluated task difficulty, training benefits, or agreement between automatic and human visualization rankings. Those experiments are the next step from a task generator to a validated evaluation method.

%% file: sections/07-future-work.tex
\section{Future Work}
\label{sec:future}
We will add variable selection and correspondence for comparisons and correlations across multiple arrays, times, and registered datasets. Vector and tensor fields need executable operators and contracts for magnitude, direction, flux, and invariants. Three-dimensional data and other visual representations---contours, height fields, glyphs, slices, isosurfaces, and volume rendering---also require attention to visibility, occlusion, and annotations. Richer operators could express paths, distributions, and specified patterns.

Better sampling should balance task families, answer classes, difficulty, feature rarity, and scientific importance while identifying equivalent queries. We will compare stratified, data-conditioned, and adaptive sampling.

For model adaptation, we should test generalization to unseen fields and compositions. Visualization comparisons need a defined task distribution, scoring policy, and agreement with intended users. Human studies should establish whether sampled variants retain their meaning and how their difficulty changes.

%% file: sections/08-summary.tex
\section{Summary}
\label{sec:summary}
We turn scientific-visualization tasks into executable questions. Our four-stage framework connects a taxonomy-based task vocabulary to mathematical definitions that determine compatible compositions and their ground-truth computations. One specification produces the image, prompt, and answer, so we can vary the data, parameters, and visual representation while controlling what the question asks.

Our 2D scalar proof of concept, Scalar Task Studio, already provides 462 compatible stage combinations, an inspectable parameter space, custom data and colormaps, and downloadable task bundles. We provide an executed example for every supported combination. We can now generate scientific-visualization questions at scale while keeping their meaning, presentation, and answers under explicit control---a foundation for training models and evaluating visualizations through tasks grounded in the data.

%% file: references.bib
@book{schroeder2006vtk,
  author = {Schroeder, Will and Martin, Ken and Lorensen, Bill},
  title = {The Visualization Toolkit},
  edition = {4},
  publisher = {Kitware},
  year = {2006},
  isbn = {978-1-930934-19-1},
  url = {https://book.vtk.org/en/latest/},
}

@article{liu2024,
  author = {Liu, Shusen and Miao, Haichao and Li, Zhimin and Olson, Matthew and Pascucci, Valerio and Bremer, Peer-Timo},
  title = {{AVA}: Towards Autonomous Visualization Agents through Visual Perception-Driven Decision-Making},
  journal = {Computer Graphics Forum},
  year = {2024}, volume = {43}, number = {3}, pages = {e15093},
  doi = {10.1111/cgf.15093},
}

@inproceedings{peterka2025,
  author = {Peterka, Tom and Mallick, Tanwi and Yildiz, Orcun and Lenz, David and Quammen, Cory and Geveci, Berk},
  title = {{ChatVis}: Large Language Model Agent for Generating Scientific Visualizations},
  booktitle = {2025 IEEE 15th Symposium on Large Data Analysis and Visualization (LDAV)},
  year = {2025}, pages = {22--32},
  doi = {10.1109/LDAV68558.2025.00007},
}

@inproceedings{liu2025,
  author = {Liu, Shusen and Miao, Haichao and Bremer, Peer-Timo},
  title = {{ParaView-MCP}: An Autonomous Visualization Agent with Direct Tool Use},
  booktitle = {2025 IEEE Visualization and Visual Analytics (VIS)},
  year = {2025}, pages = {61--65},
  doi = {10.1109/VIS60296.2025.00018},
}

@misc{wang2025,
  author = {Wang, Yiyao and Pan, Bo and Wang, Ke and Liu, Han and Mao, Jinyuan and Liu, Yuxin and Zhu, Minfeng and Huang, Xiuqi and Chen, Weifeng and Zhang, Bo and Chen, Wei},
  title = {{IntuiTF}: {MLLM}-Guided Transfer Function Optimization for Direct Volume Rendering},
  year = {2025}, howpublished = {arXiv:2506.18407v2},
  url = {https://arxiv.org/abs/2506.18407v2},
}

@misc{ai2026,
  author = {Ai, Kuangshi and Miao, Haichao and Tang, Kaiyuan and Gorski, Nathaniel and Sun, Jianxin and Liu, Guoxi and Ing{\'o}lfsson, Helgi I. and Lenz, David and Guo, Hanqi and Yu, Hongfeng and Leburu, Teja and Molash, Michael and Wang, Bei and Peterka, Tom and Wang, Chaoli and Liu, Shusen},
  title = {{SciVisAgentBench}: A Benchmark for Evaluating Scientific Data Analysis and Visualization Agents},
  year = {2026}, howpublished = {arXiv:2603.29139v4},
  url = {https://arxiv.org/abs/2603.29139v4}
}

@inproceedings{berger2024,
  author = {Berger, Matthew and Liu, Shusen},
  title = {The Visualization {JUDGE}: Can Multimodal Foundation Models Guide Visualization Design through Visual Perception?},
  booktitle = {2024 IEEE Evaluation and Beyond---Methodological Approaches for Visualization (BELIV)},
  year = {2024}, pages = {60--70},
  url = {https://arxiv.org/abs/2410.04280},
}

@article{bujack2026,
  author = {Bujack, Roxana and Lo, Li-Ta and Stam, Ethan and Biswas, Ayan and Rogers, David},
  title = {The Truth, the Whole Truth, and Nothing but the Truth: Automatic Visualization Evaluation from Reconstruction Quality},
  journal = {Computer Graphics Forum},
  year = {2026}, volume = {45}, number = {3}, pages = {e70447},
  doi = {10.1111/cgf.70447},
}

@inproceedings{wang2026literacy,
  author = {Wang, Chaoli and Do, Patrick Phuoc and Laramee, Robert S. and Joshi, Alark},
  title = {Scientific Visualization Literacy: Assessment, Challenges, and Opportunities},
  booktitle = {EuroVis 2026 Education Papers},
  year = {2026},
  url = {https://academicweb.nd.edu/~cwang11/papers/evis26-svlit.pdf}
}

@misc{do2026svlat,
  author = {Do, Patrick Phuoc and Tang, Kaiyuan and Ai, Kuangshi and Wang, Chaoli},
  title = {{SVLAT}: Scientific Visualization Literacy Assessment Test},
  year = {2026}, howpublished = {arXiv:2603.19000v2},
  url = {https://arxiv.org/abs/2603.19000v2}
}

@misc{do2026mllm,
  author = {Do, Patrick Phuoc and Ta, Chau M. and Wang, Chaoli},
  title = {Benchmarking Multimodal Large Language Models for Scientific Visualization Literacy},
  year = {2026}, howpublished = {arXiv:2607.15176v2},
  url = {https://arxiv.org/abs/2607.15176v2}
}

@misc{giovannangeli2020,
  author = {Giovannangeli, Loann and Bourqui, Romain and Giot, Romain and Auber, David},
  title = {Toward Automatic Comparison of Visualization Techniques: Application to Graph Visualization},
  year = {2020}, howpublished = {arXiv:1910.09477v2},
  url = {https://arxiv.org/abs/1910.09477v2}
}

@misc{reda2026,
  author = {Reda, Khairi and Sharma, Shambhawi and Renambot, Luc and Miranda, Fabio and Boorboor, Saeed},
  title = {Marks, Channels, and Dead Ends: Stop Running Graphical Perception Studies and Start Modeling Visualizations as Images},
  year = {2026}, howpublished = {arXiv:2608.07834v1},
  url = {https://arxiv.org/abs/2608.07834v1}
}

@article{vlat,
  author = {Lee, Sukwon and Kim, Sung-Hee and Kwon, Bum Chul},
  title = {{VLAT}: Development of a Visualization Literacy Assessment Test},
  journal = {IEEE Transactions on Visualization and Computer Graphics},
  year = {2017}, volume = {23}, number = {1}, pages = {551--560},
  doi = {10.1109/TVCG.2016.2598920}
}

@article{sun2026SASAV,
  author        = {Sun, Jiawei and Lenz, Daniel and Peterka, Tom and Yu, Han-Wei},
  title         = {{SASAV}: Self-Directed Agent for Scientific Analysis and Visualization},
  journal       = {arXiv preprint arXiv:2604.03406},
  year          = {2026},
  archiveprefix = {arXiv},
  eprint        = {2604.03406},
  url           = {https://arxiv.org/abs/2604.03406v1},
  note          = {Version 1, reviewed 3 April 2026}
}

@misc{figureqa,
  author = {Kahou, Samira Ebrahimi and Michalski, Vincent and Atkinson, Adam and Kadar, Akos and Trischler, Adam and Bengio, Yoshua},
  title = {{FigureQA}: An Annotated Figure Dataset for Visual Reasoning},
  year = {2018}, howpublished = {ICLR Workshop; arXiv:1710.07300v2},
  url = {https://arxiv.org/abs/1710.07300v2}
}

@inproceedings{dvqa,
  author = {Kafle, Kushal and Price, Brian and Cohen, Scott and Kanan, Christopher},
  title = {{DVQA}: Understanding Data Visualizations via Question Answering},
  booktitle = {IEEE/CVF Conference on Computer Vision and Pattern Recognition},
  year = {2018}, url = {https://arxiv.org/abs/1801.08163v2}
}

@inproceedings{plotqa,
  author = {Methani, Nitesh and Ganguly, Pritha and Khapra, Mitesh M. and Kumar, Pratyush},
  title = {{PlotQA}: Reasoning over Scientific Plots},
  booktitle = {IEEE Winter Conference on Applications of Computer Vision},
  year = {2020}, url = {https://arxiv.org/abs/1909.00997v3}
}

@inproceedings{chartqa,
  author = {Masry, Ahmed and Long, Do Xuan and Tan, Jia Qing and Joty, Shafiq and Hoque, Enamul},
  title = {{ChartQA}: A Benchmark for Question Answering about Charts with Visual and Logical Reasoning},
  booktitle = {Findings of the Association for Computational Linguistics: ACL 2022},
  year = {2022}, pages = {2263--2279}, doi = {10.18653/v1/2022.findings-acl.177}
}

@inproceedings{chartinstruct,
  author = {Masry, Ahmed and Shahmohammadi, Mehrad and Parvez, Md Rizwan and Hoque, Enamul and Joty, Shafiq},
  title = {{ChartInstruct}: Instruction Tuning for Chart Comprehension and Reasoning},
  booktitle = {Findings of the Association for Computational Linguistics: ACL 2024},
  year = {2024}, pages = {10387--10409}, doi = {10.18653/v1/2024.findings-acl.619}
}

@inproceedings{clevr,
  author = {Johnson, Justin and Hariharan, Bharath and van der Maaten, Laurens and Fei-Fei, Li and Zitnick, C. Lawrence and Girshick, Ross},
  title = {{CLEVR}: A Diagnostic Dataset for Compositional Language and Elementary Visual Reasoning},
  booktitle = {IEEE Conference on Computer Vision and Pattern Recognition},
  year = {2017}, url = {https://arxiv.org/abs/1612.06890}
}

@inproceedings{wehrend1990,
  author = {Wehrend, Stephen and Lewis, Clayton},
  title = {A Problem-Oriented Classification of Visualization Techniques},
  booktitle = {IEEE Visualization}, year = {1990},
  doi = {10.1109/VISUAL.1990.146375}
}

@inproceedings{springmeyer1992,
  author = {Springmeyer, Rebecca R. and Blattner, Meera M. and Max, Nelson L.},
  title = {A Characterization of the Scientific Data Analysis Process},
  booktitle = {IEEE Visualization}, year = {1992},
  doi = {10.1109/VISUAL.1992.235203}
}

@inproceedings{amar2005,
  author = {Amar, Robert and Eagan, James and Stasko, John},
  title = {Low-Level Components of Analytic Activity in Information Visualization},
  booktitle = {IEEE Symposium on Information Visualization}, year = {2005},
  doi = {10.1109/INFVIS.2005.1532136}
}

@article{brehmer2013,
  author = {Brehmer, Matthew and Munzner, Tamara},
  title = {A Multi-Level Typology of Abstract Visualization Tasks},
  journal = {IEEE Transactions on Visualization and Computer Graphics},
  year = {2013}, volume = {19}, number = {12}, pages = {2376--2385},
  doi = {10.1109/TVCG.2013.124}
}

@article{schulz2013,
  author = {Schulz, Hans-J{\"o}rg and Nocke, Thomas and Heitzler, Magnus and Schumann, Heidrun},
  title = {A Design Space of Visualization Tasks},
  journal = {IEEE Transactions on Visualization and Computer Graphics},
  year = {2013}, volume = {19}, number = {12}, pages = {2366--2375},
  doi = {10.1109/TVCG.2013.120}
}

@article{rind2016,
  author = {Rind, Alexander and Aigner, Wolfgang and Wagner, Markus and Miksch, Silvia and Lammarsch, Tim},
  title = {Task Cube: A Three-Dimensional Conceptual Space of User Tasks in Visualization Design and Evaluation},
  journal = {Information Visualization}, volume = {15}, number = {4}, pages = {288--300},
  year = {2016}, doi = {10.1177/1473871615621602}
}

@inproceedings{laha2015,
  author = {Laha, Bireswar and Bowman, Doug A. and Laidlaw, David H. and Socha, John J.},
  title = {A Classification of User Tasks in Visual Analysis of Volume Data},
  booktitle = {IEEE Scientific Visualization}, year = {2015},
  doi = {10.1109/SciVis.2015.7429485}
}

@misc{partovi2025,
  author = {Partovi, Mahsa and Iuricich, Federico},
  title = {Visualizing Spatial Point Clouds: A Task-Oriented Taxonomy},
  year = {2025}, howpublished = {arXiv:2510.02651v1},
  url = {https://arxiv.org/abs/2510.02651v1}
}

@article{vila,
  author = {Cui, Yuan and Ge, Lily W. and Ding, Yiren and Harrison, Lane and Yang, Fumeng and Kay, Matthew},
  title = {Promises and Pitfalls: Using Large Language Models to Generate Visualization Items},
  journal = {IEEE Transactions on Visualization and Computer Graphics},
  year = {2025}, volume = {31}, number = {1}, pages = {1094--1104},
  doi = {10.1109/TVCG.2024.3456309},
  url = {https://mucollective.northwestern.edu/project/2024-llm-vis-items}
}

@misc{li2025recall,
  author = {Li, Zhimin and Miao, Haichao and Yan, Xinyuan and Pascucci, Valerio and Berger, Matthew and Liu, Shusen},
  title = {See or Recall: A Sanity Check for the Role of Vision in Solving Visualization Question Answer Tasks with Multimodal LLMs},
  year = {2025}, howpublished = {arXiv:2504.09809v2},
  url = {https://arxiv.org/abs/2504.09809v2}
}

@article{nardini2021testing,
  author = {Nardini, Pascal and Chen, Min and Bujack, Roxana and B{\"o}ttinger, Michael and Scheuermann, Gerik},
  title = {A Testing Environment for Continuous Colormaps},
  journal = {IEEE Transactions on Visualization and Computer Graphics},
  volume = {27},
  number = {2},
  pages = {1043--1053},
  year = {2021},
  doi = {10.1109/TVCG.2020.3028955}
}

@article{ohana2024well,
  author = {Ohana, Ruben and McCabe, Michael and Meyer, Lucas and Morel, Rudy and Agocs, Fruzsina J. and Beneitez, Miguel and Berger, Marsha and Burkhart, Blakesley and Dalziel, Stuart B. and Fielding, Drummond B. and others},
  title = {The Well: A Large-Scale Collection of Diverse Physics Simulations for Machine Learning},
  journal = {Advances in Neural Information Processing Systems},
  volume = {37},
  pages = {44989--45037},
  year = {2024},
  url = {https://arxiv.org/abs/2412.00568}
}

@techreport{nguyen2026sciviscatalog,
  author       = {Nguyen, Huyen Ngoc and Bujack, Roxana Barbara and Grosset, Pascal and Lo, Li-Ta},
  title        = {A Dataset Catalog for Scientific Visualization},
  institution  = {Los Alamos National Laboratory (LANL), Los Alamos, NM (United States)},
  doi          = {10.2172/17430002},
  url          = {https://www.osti.gov/biblio/17430002},
  place        = {United States},
  year         = {2026},
  month        = {11}}
